\documentclass[letterpaper]{article} 
\usepackage[preprint]{aaai2027}  
\usepackage[hyphens]{url}  
\usepackage{graphicx} 
\usepackage{natbib}  
\usepackage{caption} 
\usepackage{amsmath}
\usepackage{amssymb}

\usepackage{booktabs}
\usepackage{multirow}

\title{UFST: Uncertainty-Guided View Fusion via Evidential Routing for Spatial Domain Identification}
\author{
    Yunhua Jia,
    Jixuan Peng,
    Ying Cao,
    Weiran Cai\corresponding
}
\affiliations{
    School of Computer Science and Technology, Soochow University, Suzhou, China\\
    \{20244027012, 20254227072, 20255227082\}@stu.suda.edu.cn, wrcai@suda.edu.cn
}

\begin{document}

\maketitle

\begin{abstract}

Spatial domain identification is a fundamental task in spatial
transcriptomics, requiring effective integration of spatial and
transcriptomic information.
However, the reliability of these two sources varies across spots:
spatial relationships may become misleading near tissue boundaries,
whereas expression information can be degraded by sparsity and noise.
We propose \textbf{UFST}, an uncertainty-guided view fusion framework based on evidential routing, which formulates spatial--expression integration as a spot-wise reliability decision.
UFST estimates Dirichlet opinions for the spatial and expression
representations and uses spatial uncertainty to modulate the
contribution of expression information for each spot.
When neither view provides reliable evidence, we preserve the resulting
uncertainty through \emph{Targeted Universum Generation} (TUG), which
identifies potentially ambiguous boundary neighborhoods and regularizes
their intermediate representations toward an uninformative Dirichlet
opinion.
This yields a unified \emph{route-or-abstain} mechanism: spatial
uncertainty guides adaptive fusion, whereas joint uncertainty triggers
low-evidence supervision for unresolved boundary ambiguity.
Experiments on 13 tissue sections from four public benchmarks show that
UFST consistently outperforms strong baselines, improving the
average ARI over the strongest competing method by $7.76$ percentage
points, together with consistent gains in NMI and ACC.
\end{abstract}

\section{Introduction}

Spatial transcriptomics (ST) jointly measures gene expression and
spatial coordinates in intact tissues, providing a powerful means to
characterize spatially organized molecular programs and tissue
architectures~\cite{bib21,bib34}.
A fundamental task in ST analysis is \emph{spatial domain
identification}, which partitions measured spots into spatially
coherent and transcriptionally related tissue regions~\cite{bib36,bib22}.
Accurate domain identification provides a structural basis for
downstream analyses, including cell-type annotation, characterization
of tissue organization, and investigation of disease-associated
microenvironments.

Early approaches applied general-purpose clustering algorithms, such as
$K$-means and Louvain, directly to expression profiles
~\cite{bib5,bib6}.
Because they ignore spatial relationships, these methods may fragment
continuous tissue structures.
Graph-based approaches, including SpaGCN, DeepST, STAGATE, and SEDR,
therefore incorporate spatial adjacency into representation learning
~\cite{bib7,bib8,bib9,bib10}.
More recent self-supervised methods, such as stDCL and spCLUE, further
exploit structural or cross-view consistency through contrastive
learning~\cite{bib12,bib13}.
Nevertheless, spatial and expression information are not uniformly
reliable across a tissue: spatial adjacency can be misleading near
domain boundaries, whereas expression similarity can be distorted by
sparse measurements, technical noise, and mixed cellular composition.
\emph{Existing methods therefore lack a principled mechanism to
determine which evidence source should be trusted for each spot.}

Predictive uncertainty provides a natural means to characterize such
spot-specific reliability.
Evidential deep learning represents a prediction as a Dirichlet
opinion, allowing uncertainty to be estimated from the amount of
accumulated class evidence~\cite{bib29,bib30}.
The value of evidential uncertainty has been demonstrated for
prototype learning and spatial pairwise regularization in ST~\cite{bib14}. 
However, uncertainty has primarily been used to reweight training objectives, rather than to directly construct spot-wise fused
representations.

Here, we propose \textbf{UFST}, a framework that performs
spot-wise spatial--expression integration via evidential routing for
spatial domain identification.
UFST follows a unified \emph{route-or-abstain} principle.
Its evidential routing mechanism estimates spot-wise Dirichlet opinions
and uses spatial uncertainty to adapt the contribution of expression
information, rather than applying a uniform fusion rule across the
tissue.
When both spatial and expression information are uncertain, the remaining ambiguity cannot be solved by
routing.
We therefore introduce \emph{Targeted Universum Generation} (TUG),
which selects spatially adjacent, pseudo-label-disagreeing spot pairs
with high residual cross-view uncertainty and regularizes their
intermediate representations toward an uninformative Dirichlet opinion.
UFST thus adapts expression compensation to local spatial reliability
while establishing a low-evidence buffer around unresolved boundaries.

Our contributions are summarized as follows:
\begin{itemize}
    \item We introduce spot-wise evidential routing, which converts spatial
    Dirichlet uncertainty into adaptive fusion coefficients and modulates
    the contribution of expression information according to local spatial
    reliability.

    \item We introduce Targeted Universum Generation, which imposes an
uninformative Dirichlet target on ambiguous representations around
potential domain boundaries, thereby mitigating overconfident boundary
assignments. Together with evidential routing, it
    establishes a unified \emph{route-or-abstain} framework.

    \item Extensive experiments on 13 tissue sections from four public
    benchmarks demonstrate consistent improvements over strong
    baselines. UFST improves the average ARI over the best competing
    method by $7.76$ percentage points, together with consistent gains
    in NMI and ACC.
\end{itemize}

\section{Related Work}

\subsection{Graph Self-Supervised Learning}
Graph self-supervised learning aims to learn representations from graph structures and node attributes without the need for manual labels~\cite{bib23,bib33}. Representative self-supervised paradigms include mutual information maximization~\cite{bib24,bib25}, contrastive learning~\cite{bib26}, and masked feature reconstruction~\cite{bib27,bib28}. These paradigms have also been
adapted to spatial transcriptomics, particularly for spatial domain
identification. For instance, methods like GraphST~\cite{bib37}, stDCL, and spCLUE leverage graph structures and self-supervised objectives to learn discriminative representations of spatial spots. However, existing methods primarily emphasize structural or cross-view consistency without explicitly evaluating the reliability of different views at the individual spot level. UFST introduces evidential uncertainty to modulate the fusion of diverse structural representations, offering an effective complement to graph self-supervised learning.
\paragraph{Evidential and Universum Learning.}
Evidential deep learning represents class-level
evidence as parameters of a Dirichlet distribution, enabling predictive
uncertainty to be derived from accumulated evidence
~\cite{bib29,bib30}, providing an alternative to deterministic probabilities
by distinguishing strong support from insufficient evidence.
In ST, PREST introduces evidential uncertainty into spatial domain
identification through evidence-aware prototype learning and
uncertainty-aware reconstruction~\cite{bib14}.
Separately, Universum learning constructs auxiliary samples that cannot be confidently assigned to any target class, thereby encouraging conservative behavior on ambiguous inputs
~\cite{bib31}.
UFST instead uses Dirichlet evidence to route spatial and expression representations, and residual uncertainty to target Universum regularization at unresolved boundaries.

\begin{figure*}[t]
\centering
\includegraphics[width=1.0\textwidth]{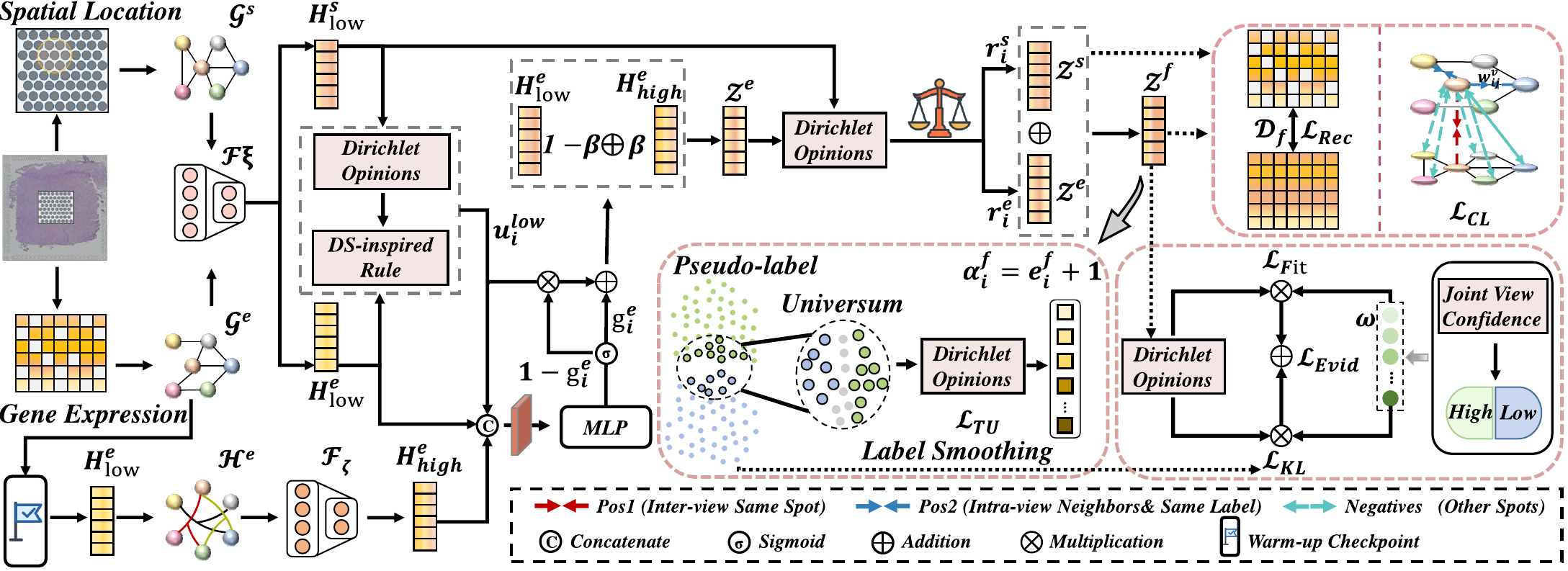}
\caption{
Overview of UFST. Fusion of spot-wise spatial and expression representations are guided by the Dirichlet certainty of evidence. Reliable spots are fused according to view confidence, whereas ambiguous boundary spots trigger Targeted Universum Generation and are regularized toward an uninformative Dirichlet opinion.
}
\label{fig1}
\end{figure*}

\section{Methods}

\subsection{Problem Formulation and Overview}

Let $\mathbf{X}\in\mathbb{R}^{N\times G}$ denote the expression
matrix of $N$ spots over $G$ genes, and let
$\mathbf{P}\in\mathbb{R}^{N\times 2}$ contain their spatial
coordinates.
Given the number of spatial domains $K$, our goal is to learn a
representation $\mathbf{Z}\in\mathbb{R}^{N\times d}$ from which the
spots can be partitioned into $K$ spatially coherent and
transcriptionally related domains.

UFST constructs two candidate representations:
a spatial representation $\mathbf{Z}^{\mathrm{s}}$ encoding tissue adjacency,
and an expression representation $\mathbf{Z}^{\mathrm{e}}$ encoding transcriptional relations.
A shared evidential head estimates spot-wise uncertainty, with spatial
uncertainty controlling the contribution of the expression candidate.
When both candidates remain uncertain, Targeted Universum Generation
(TUG) converts the residual ambiguity into low-evidence supervision,
yielding a unified \emph{route-or-abstain} framework.
\subsection{Spatial and Expression Candidate Encoding}
We construct a spatial graph
$\mathcal{G}^{\mathrm{s}}=(\mathbf{X},\mathbf{A}^{\mathrm{s}})$ from $k$-nearest
neighbors in the coordinate space and an expression graph
$\mathcal{G}^{\mathrm{e}}=(\mathbf{X},\mathbf{A}^{\mathrm{e}})$ from nearest neighbors
in the expression space.
The two views are processed by a shared residual graph encoder
\begin{align}
\mathbf{H}_{l}^{v}
&=
\operatorname{ELU}\!\left(
\mathbf{A}^{v}\mathbf{H}_{l-1}^{v}\mathbf{W}_{l}
+
\mathbf{H}_{l-1}^{v}\mathbf{W}_{l}
\right),\quad v\in\{\mathrm{s},\mathrm{e}\},
\label{eq:graph_encoder}
\end{align}
where $\mathbf H_0^v=\mathbf X$. The transformation in
Eq.~\eqref{eq:graph_encoder}, denoted by $\mathcal F_{\xi}$, is shared
between the spatial and expression views.
We use $L=2$ layers and obtain
$\mathbf Z^{\mathrm{s}}=\mathbf H_L^{\mathrm{s}}$ and
$\mathbf H_{\mathrm{low}}^{\mathrm{e}}=\mathbf H_L^{\mathrm{e}}$.

The expression graph captures pairwise transcriptional similarity, but
may miss relations among multiple co-expressed spots~\cite{bib38,bib39}.
We construct a hypergraph from mutual
$k$-nearest neighbors in
$\mathbf{H}_{\mathrm{low}}^{\mathrm{e}}$.
For each center spot, a hyperedge contains the center and all spots
that are its mutual neighbors.
We obtain the high-order expression representation by applying an
MLP-based hypergraph encoder $\mathcal F_{\zeta}$ to the propagated
expression features:
\begin{equation}
\mathbf H_{\mathrm{high}}^{\mathrm{e}}
=
\mathcal F_{\zeta}\!\left(\mathbf B\mathbf X\right).
\label{eq:hypergraph}
\end{equation}
Here, $\mathbf B=\mathbf D_v^{-\frac12}
\mathbf M\mathbf D_e^{-1}\mathbf M^\top
\mathbf D_v^{-\frac12}$ is the normalized hypergraph propagation
matrix, where $\mathbf M$ is the hypergraph incidence matrix, and
$\mathbf D_v$ and $\mathbf D_e$ denote the node- and hyperedge-degree
matrices, respectively. The complete expression representation $\mathbf Z^{\mathrm e}$ integrates both low- and high-order
representations based on the certainty of evidence. The principal
evidential routing operation is then performed between
$\mathbf{Z}^{s}$ and $\mathbf{Z}^{e}$.

\subsection{Evidential Spatial--Expression Routing}

Conventional classifiers produce a single categorical distribution,
which indicates class preference but does not explicitly distinguish strong evidence from insufficient information.
Evidential learning instead represents the class probabilities of each
spot by a Dirichlet distribution. The resulting Dirichlet opinion decomposes a prediction into
class-specific belief masses and an uncommitted uncertainty mass.

\paragraph{Dirichlet opinions.}
A shared evidential head maps either candidate
representation to nonnegative class evidence:
\begin{equation}
\mathbf{e}_{i}^{v}
=
\operatorname{softplus}
\!\left(
g_{\theta}(\mathbf{z}_{i}^{v})
\right),
\qquad
\boldsymbol{\alpha}_{i}^{v}
=
\mathbf{e}_{i}^{v}+\mathbf{1},
\label{eq:evidence}
\end{equation}
where $v\in\{\mathrm{s},\mathrm{e}\}$ and
$\boldsymbol{\alpha}_{i}^{v}$ are the concentration parameters of a Dirichlet distribution
over $K$ domains.
Its total strength, uncertainty, and reliability are
\begin{equation}
S_{i}^{v}
=
\sum_{k=1}^{K}\alpha_{ik}^{v},
\qquad
u_{i}^{v}
=
\frac{K}{S_{i}^{v}},
\qquad
c_{i}^{v}
=
1-u_{i}^{v}.
\label{eq:uncertainty}
\end{equation}

\paragraph{Joint expression view.} Applying the shared evidential head to
$\mathbf h_{i,\mathrm{low}}^{\mathrm e}$ yields its Dirichlet opinion, with which we obtain an uncertainty $u_i^{\mathrm{low}}$ using the
Dempster--Shafer rule~\cite{bib35}.
The expression gate is then defined as
\begin{equation}
\begin{aligned}
\mathbf g_i^{\mathrm e}
&=
\sigma\!\left(
\phi\!\left[
\mathbf h_{i,\mathrm{low}}^{\mathrm e}
\Vert
\mathbf h_{i,\mathrm{high}}^{\mathrm e}
\Vert
u_i^{\mathrm{low}}
\right]
\right),
\\[-2pt]
\boldsymbol{\beta}_i
&=
\mathbf g_i^{\mathrm e}
+
(\mathbf 1-\mathbf g_i^{\mathrm e})u_i^{\mathrm{low}},
\end{aligned}
\label{eq:expression_gate}
\end{equation}
where $\phi(\cdot)$ is an MLP-based gating network and
$\sigma(\cdot)$ is the sigmoid function.
The expression candidate is
\begin{equation}
\mathbf z_i^{\mathrm e}
=
(\mathbf 1-\boldsymbol{\beta}_i)
\odot\mathbf h_{i,\mathrm{low}}^{\mathrm e}
+
\boldsymbol{\beta}_i
\odot\mathbf h_{i,\mathrm{high}}^{\mathrm e}.
\label{eq:expression_candidate}
\end{equation}
Thus, greater ambiguity in the low-order evidence increases the
contribution of group-level expression information.
The resulting $\mathbf Z^{\mathrm e}$ is subsequently combined with
$\mathbf Z^{\mathrm s}$ through spot-wise evidential routing.

\paragraph{Spot-wise evidential routing.}
To construct the fused representation, we use the spatial candidate as
the structural reference and adapt the contribution of expression
information according to spatial uncertainty. The routing coefficients
are
\begin{equation}
r_i^{\mathrm{e}}=\operatorname{clip}_{[0.2,\,0.8]}(u_i^{\mathrm{s}}),
\qquad
r_i^{\mathrm{s}}=1-r_i^{\mathrm{e}}.
\label{eq:routing_weights}
\end{equation}
Clipping limits reliance on either view, and the routing coefficients are treated as constants during backpropagation.
The fused representation is then
\begin{equation}
\mathbf{z}_{i}^{\mathrm{f}}
=
r_i^{\mathrm{s}}\mathbf{z}_{i}^{\mathrm{s}}
+
r_i^{\mathrm{e}}\mathbf{z}_{i}^{\mathrm{e}},
\label{eq:evidential_routing}
\end{equation}
A low $u_i^{\mathrm{s}}$ preserves the spatial representation,
whereas a high $u_i^{\mathrm{s}}$ increases the contribution of expression
information. The expression uncertainty $u_i^{\mathrm{e}}$ is subsequently used
together with $u_i^{\mathrm{s}}$ to identify residual ambiguity. The shared
evidential head is also applied to $\mathbf{z}_{i}^{\mathrm{f}}$ to obtain
$\boldsymbol{\alpha}_{i}^{\mathrm{f}}$, $u_i^{\mathrm{f}}$, and $c_i^{\mathrm{f}}$ for subsequent
training.
\paragraph{Construction of pseudo-labels.}
After warm-up, we obtain spatial-, expression-, and fused-view
pseudo-labels by applying $K$-means to the corresponding
representations:
\begin{equation}
\widehat{\boldsymbol y}^{\,v}
=
\operatorname{KMeans}(\mathbf Z^{v},K),
\qquad
v\in\{\mathrm{s},\mathrm{e},\mathrm{f}\}.
\label{eq:pseudo_labels}
\end{equation}
The cluster indices are aligned using Hungarian
matching. The fused pseudo-label $\widehat{\boldsymbol y}^{\,\mathrm{f}}$ supervises evidential learning
and TUG, whereas the view-specific pseudo-labels
$\widehat{\boldsymbol y}^{\,\mathrm{s}}$ and
$\widehat{\boldsymbol y}^{\,\mathrm{e}}$ are used only to define local positive pairs.

During the first half of fine-tuning, we set
$\widetilde y_i^{\,\mathrm{f}}=\widehat y_i^{\,\mathrm{f}}$.
During the second half, spots with sufficiently confident evidential
predictions are refined as
\begin{equation}
\widetilde y_i^{\,\mathrm{f}}
=
\begin{cases}
\displaystyle
\arg\max_k e_{ik}^{\mathrm{f}},
&
c_i^{\mathrm{f}}>\delta,\\[4pt]
\widehat y_i^{\,\mathrm{f}},
&
c_i^{\mathrm{f}}\leq\delta,
\end{cases}
\label{eq:pseudo_refinement}
\end{equation}
where $c_i^{\mathrm{f}}=1-u_i^{\mathrm{f}}$ and $\delta$ is the
confidence threshold.
The refined label
$\widetilde y_i^{\,\mathrm{f}}$ is then used in the evidential and TUG
objectives. The refined fused pseudo-label is converted into a smoothed target:
\begin{equation}
\widetilde{\mathbf{y}}_{i}
=
(1-\epsilon_{s})
\operatorname{onehot}(\widetilde{y}_{i}^{\,f})
+
\frac{\epsilon_{s}}{K}\mathbf{1}.
\label{eq:label_smoothing}
\end{equation}

\paragraph{Evidential commitment on reliable spots.}
In order to establish reasonable view routing, we aim to maximize the likelihood only on reliable spots. We select the relatively reliable spots
\begin{equation}
I_i
=
\mathbb{I}\!\left[
\omega_i\geq\operatorname{median}(\boldsymbol{\omega})
\right],
\label{eq:reliability_weight}
\end{equation}
with the reliability weight $\omega_i
=(1-\eta_t)+\eta_t\omega^0_i$ and $\eta_t$ increases linearly from zero to one during the first half of training. Here, $\omega^0_i
=
c_i^{\mathrm{f}}/2\cdot
\left[
1+
\mathbb{I}
(
c_i^{\mathrm{s}}>\rho,\;
c_i^{\mathrm{e}}>\rho
)
\right]\in[0,1]$ combines the fused confidence with
an agreement bonus when the spatial and expression views are both confident. where $\rho$ is the confidence threshold used to determine whether an
individual view provides sufficiently strong evidence.

The evidential head represents the
class-probability vector
$\mathbf p_i$ as a random variable drawn from
$\operatorname{Dir}(\boldsymbol{\alpha}_i^{\mathrm{f}})$.
For a Dirichlet distribution, this expected log-likelihood has the closed form
\begin{equation}
\mathbb{E}_{\mathbf p_i\sim
\operatorname{Dir}(\boldsymbol{\alpha}_i^{\mathrm{f}})}
[\log p_{ik}]
=
\psi(\alpha_{ik}^{\mathrm{f}})
-
\psi(S_i^{\mathrm{f}}),
\label{eq:expected_log_probability}
\end{equation}
where $\psi(\cdot)$ is the digamma function (derivative of
log-gamma function).
Accordingly, under the fused Dirichlet
opinion, the reliability-weighted evidence-fitting loss is
\begin{equation}
\mathcal L_{\mathrm{Fit}}
=
\frac{
\displaystyle
\sum_{i=1}^{N}
\omega_i I_i
\sum_{k=1}^{K}
\widetilde y_{ik}
\left[
\psi(S_i^{\mathrm{f}})
-
\psi(\alpha_{ik}^{\mathrm{f}})
\right]
}{
\displaystyle
\sum_{i=1}^{N}
\omega_i I_i+\epsilon
}.
\label{eq:evidence_fit}
\end{equation}
Minimizing this loss encourages reliable spots to accumulate evidence for their pseudo-label classes.

Meanwhile, to suppress unsupported evidence assigned to non-target classes, we construct the modified concentration parameter
\begin{equation}
\widetilde{\boldsymbol{\alpha}}_{i}
=
\operatorname{onehot}(\widetilde y_i^{\,f})
+
\left[
\mathbf 1-\operatorname{onehot}(\widetilde y_i^{\,f})
\right]
\odot
\boldsymbol{\alpha}_{i}^{\mathrm{f}}.
\label{eq:adjusted_alpha}
\end{equation}
We remove spurious non-target evidence by minimizing 
\begin{equation}
\mathcal{L}_{\mathrm{KL}}
=
\frac{1}{N}
\sum_{i=1}^{N}
\omega_i\,
D_{\mathrm{KL}}
\left[
\operatorname{Dir}
(\widetilde{\boldsymbol{\alpha}}_{i})
\;\middle\|\;
\operatorname{Dir}(\mathbf{1})
\right].
\label{eq:evidence_kl}
\end{equation}
It thereby suppresses unsupported evidence in non-target classes
($\alpha_{ik}^{\mathrm f}\rightarrow 1$ for
$k\neq\widetilde y_i^{\,\mathrm f}$) without penalizing the evidence
accumulated for the assigned class
($\widetilde{\alpha}_{ik}=1$ for
$k=\widetilde y_i^{\,\mathrm f}$).

For all classes, the evidential commitment objective is
\begin{equation}
\mathcal{L}_{\mathrm{Evid}}
=
\mathcal{L}_{\mathrm{Fit}}
+
\lambda_{\mathrm{KL}}(t)
\mathcal{L}_{\mathrm{KL}},
\label{eq:evidential_loss}
\end{equation}
where $\lambda_{\mathrm{KL}}(t)$ is gradually annealed. 
Minimizing $\mathcal L_{\mathrm{Evid}}$ provides the uncertainty
estimates used for adaptive fusion and reliable-spot supervision.

\subsection{Targeted Abstention under Ambiguity}

Spatial uncertainty increases the contribution of expression
information when spatial evidence is weak. To identify cases in which
expression information is also insufficient, we define the spot-wise
residual ambiguity as
\begin{equation}
b_i^{\mathrm{res}}
=
u_i^{\mathrm{s}}u_i^{\mathrm{e}}.
\label{eq:residual_ambiguity}
\end{equation}
which becomes large only when both spatial and expression evidence are
insufficient. Let $\mathcal E^{\mathrm{s}}$ denote the spatial edge set. We consider spatial edges whose endpoints receive different fused
pseudo-labels:
\begin{equation}
\mathcal{C}
=
\left\{
(i,j)\in\mathcal{E}^{\mathrm{s}}
:
\widetilde{y}_{i}^{\,f}
\neq
\widetilde{y}_{j}^{\,f}
\right\}.
\label{eq:candidate_edges}
\end{equation}
Each candidate edge is scored by $q_{ij}=b_i^{\mathrm{res}}
+b_j^{\mathrm{res}}$.
We retain up to $B=\lceil rN\rceil$ candidate edges with the largest ambiguity scores
\begin{equation}
\mathcal{U}
=
\operatorname{Top}_{\min(B,|\mathcal C|)}
\left(
\left\{
((i,j),q_{ij})
:
(i,j)\in\mathcal C
\right\}
\right).
\label{eq:selected_edges}
\end{equation}
Here, $\operatorname{Top}_{m}$ returns the identities of the $m$ edges with the largest scores.
For each selected edge across the potential domain boundary, we introduce an intermediate representation of the spot pair with \emph{Targeted Universum Generation} (TUG) 
\begin{equation}
\mathbf{z}_{ij}^{u}
=
\frac{1}{2}
(\mathbf{z}_{i}^{\mathrm{f}}+\mathbf{z}_{j}^{\mathrm{f}}),
\label{eq:universum}
\end{equation}
which should be treated as uninformative targets due to ambiguity. Using the shared evidential head, we obtain
$\boldsymbol{\alpha}_{ij}^{u}$ from $\mathbf z_{ij}^{u}$
and preserve its uncertainty by minimizing

\begin{equation}
\mathcal{L}_{\mathrm{TU}}
=
\frac{1}{\max(1,|\mathcal{U}|)}
\sum_{(i,j)\in\mathcal{U}}
D_{\mathrm{KL}}
\left[
\operatorname{Dir}
\left(
\boldsymbol{\alpha}_{ij}^{u}
\right)
\;\middle\|\;
\operatorname{Dir}(\mathbf{1})
\right],
\label{eq:tug_loss}
\end{equation}
which drives their evidence toward zero and creates a low-evidence
buffer around unresolved boundaries where both views are ambiguous.
We therefore refer to $\mathcal{L}_{\mathrm{TU}}$ as the targeted
abstention objective.

\subsection{Reliability-Aware Representation Regularization}
\label{sec:representation_regularization}

Beyond evidential routing and targeted abstention, we regularize the
latent space with
$\mathcal L_{\mathrm{Reg}}
=\lambda_{\mathrm{rec}}\mathcal L_{\mathrm{Rec}}
+\lambda_{\mathrm{cl}}\mathcal L_{\mathrm{CL}}$,
where expression reconstruction preserves transcriptionally informative
variation and contrastive learning promotes cross-view alignment and
reliability-aware local consistency.

\paragraph{Expression reconstruction.}

Let $\mathcal D_{\mathrm{f}}$ denote a learnable expression decoder.
We reconstruct the expression input from the routed representation:
\begin{equation}
\mathcal L_{\mathrm{Rec}}
=
\frac{1}{N}
\left\|
\mathbf X-\mathcal D_{\mathrm{f}}(\mathbf Z^{\mathrm{f}})
\right\|_{F}^{2}.
\label{eq:reconstruction_loss}
\end{equation}
This objective prevents the routing process from discarding
transcriptionally informative variation.
\paragraph{Reliability-aware contrastive learning.}
We shape the geometry of latent space through the contrastive loss that imposes inter-view alignment and intra-view local consistency $\mathcal L_{\mathrm{CL}}=\mathcal L_{\mathrm{Inter}}+\mathcal L_{\mathrm{Intra}}$. 

For each view $v\in\{\mathrm{s},\mathrm{e}\}$, let
$\mathcal N_i^v$ denote the neighborhood of spot $i$. We define
$\mathcal P_i^v=\{j\in\mathcal N_i^v:
\widehat y_j^{\,v}=\widehat y_i^{\,v},\,j\neq i\}$ and
$\Omega^v=\{i:|\mathcal P_i^v|>0\}$. Each positive is weighted by
\[
w_{ij}^v
=
\frac{\exp(-3u_j^{\mathrm{f}})}
{\sum_{p\in\mathcal P_i^v}\exp(-3u_p^{\mathrm{f}})},
\qquad j\in\mathcal P_i^v,
\]
where $u_j^{\mathrm{f}}$ is the fused evidential uncertainty.
The reliability-aware intra-view contrastive loss is then

\begin{table*}[t]
\centering
{\small
\setlength{\tabcolsep}{3.1mm}
\renewcommand{\arraystretch}{1.4}
\begin{tabular}{lccccccccc}
\toprule
\raisebox{1.5ex}{Dataset} &
\shortstack{SpaGCN\\NM21} &
\shortstack{DeepST\\NAR22} &
\shortstack{STAGATE\\NC22} &
\shortstack{SEDR\\GM24} &
\shortstack{CSA\\BIB25} &
\shortstack{stDCL\\AS25} &
\shortstack{spCLUE\\GB25} &
\shortstack{PREST\\AAAI26} &
\shortstack{UFST\\OURS} \\
\midrule
MERFISH(4-0) & 0.1355 & 0.2033 & 0.2951 & 0.2447 & 0.2410 & 0.5495 & \underline{0.6288} & 0.1759 & \textbf{0.7281} \\
MERFISH(4-1) & 0.3582 & 0.3571 & 0.4543 & 0.4607 & 0.6642 & \underline{0.7708} & 0.7642 & 0.3492 & \textbf{0.8233} \\
MERFISH(4-2) & 0.3082 & 0.3434 & 0.4862 & 0.4566 & 0.6344 & 0.6175 & \underline{0.8095} & 0.4830 & \textbf{0.8144} \\
MERFISH(6-0) & 0.1670 & 0.2686 & 0.4238 & 0.3209 & 0.3655 & 0.5125 & \underline{0.5357} & 0.2995 & \textbf{0.6844} \\
MERFISH(6-1) & 0.2869 & 0.3575 & 0.4657 & 0.5043 & 0.5094 & \underline{0.7105} & 0.6498 & 0.5920 & \textbf{0.7934} \\
MERFISH(6-2) & 0.2292 & 0.3324 & 0.4392 & 0.4662 & 0.5252 & 0.5863 & \underline{0.6876} & 0.4587 & \textbf{0.7435} \\
MERFISH(8-0) & 0.3834 & 0.3362 & 0.4217 & 0.4822 & 0.6334 & \underline{0.7856} & 0.7074 & 0.4105 & \textbf{0.9069} \\
MERFISH(8-1) & 0.3144 & 0.4838 & 0.4697 & 0.5553 & 0.6542 & 0.6614 & \underline{0.7845} & 0.4846 & \textbf{0.8480} \\
MERFISH(8-2) & 0.3051 & 0.4625 & 0.5220 & 0.5568 & 0.5218 & 0.7171 & \underline{0.7964} & 0.5421 & \textbf{0.8512} \\
DLPFC(151671) & 0.5308 & 0.5515 & 0.6001 & 0.5975 & 0.6472 & 0.6742 & \underline{0.8077} & 0.8019 & \textbf{0.8417} \\
DLPFC(151672) & 0.5530 & 0.5523 & 0.6219 & 0.5942 & 0.4502 & 0.7722 & \underline{0.7732} & 0.7457 & \textbf{0.8147} \\
MHM & 0.1374 & 0.2955 & 0.3745 & 0.3878 & 0.2850 & 0.4160 & \underline{0.4392} & 0.3326 & \textbf{0.5060} \\
MAB & 0.3934 & 0.4195 & 0.3799 & 0.4359 & 0.3731 & \underline{0.4467} & 0.4364 & 0.4208 & \textbf{0.4737} \\
\midrule
Average & 0.3156 & 0.3818 & 0.4580 & 0.4664 & 0.5004 & 0.6323 & \underline{0.6785} & 0.4690 & \textbf{0.7561} \\
\bottomrule
\end{tabular}
}
\caption{Performance comparison across datasets in terms of ARI.
Best values are bolded and second-best values are underlined.}
\label{tab:ari_compare}
\end{table*}

\begin{equation}
\begin{split}
\mathcal L_{\mathrm{Intra}}
={}&\frac{1}{2}\sum_{v\in\{\mathrm{s},\mathrm{e}\}}
\frac{1}{|\Omega^v|}\\
&\times\sum_{i\in\Omega^v}-\log
\frac{\sum_{j\in\mathcal P_i^v}w_{ij}^v
\operatorname{sim}(\mathbf z_i^v,\mathbf z_j^v)}
{\sum_{k\neq i}\operatorname{sim}(\mathbf z_i^v,\mathbf z_k^v)}.
\end{split}
\label{eq:intra_view_loss}
\end{equation}
where
$\operatorname{sim}(\mathbf z_i^v,\mathbf z_j^v)
=
\exp((\mathbf z_i^v)^\top\mathbf z_j^v/
\tau)$
is the temperature-scaled intra-view similarity. To align both views, we construct the symmetric inter-view objective 
\begin{equation}
\mathcal L_{\mathrm{Inter}}
=
\frac{1}{2N}
\sum_{i=1}^{N}
\left(
\ell_i^{\mathrm{s}\rightarrow\mathrm{e}}
+
\ell_i^{\mathrm{e}\rightarrow\mathrm{s}}
\right).
\label{eq:inter_view_loss}
\end{equation}
with the directional cross-view contrastive loss for spot $i$ defined as
$\ell_i^{a\rightarrow b}
=
-\log\left[
\operatorname{sim}(\mathbf z_i^a,\mathbf z_i^b)
/
\sum_{j=1}^{N}
\operatorname{sim}(\mathbf z_i^a,\mathbf z_j^b)
\right]$,
where
$(a,b)\in
\{(\mathrm{s},\mathrm{e}),(\mathrm{e},\mathrm{s})\}$.

\subsection{Training and Optimization}

Since manual domain annotations are unavailable, UFST derives
supervision from the learned representations through a two-stage
training strategy. 

\paragraph{Warm-up stage.} During the warm-up stage, the model learns stable spatial and
expression representations by combining reconstruction and cross-view
alignment
\begin{equation}
\mathcal L_{\mathrm{warm}}
=
\mathcal L_{\mathrm{Rec}}^{\mathrm{warm}}
+
\lambda_{w}\mathcal L_{\mathrm{Inter}},
\label{eq:warm}
\end{equation}
where $\mathcal L_{\mathrm{Rec}}^{\mathrm{warm}}$ jointly optimizes
the reconstruction of the spatial, expression, and routed
representations, while $\mathcal L_{\mathrm{Inter}}$ is activated only
in the later half of warm-up to avoid enforcing cross-view alignment
before the latent space is sufficiently stabilized.

\paragraph{Fine-tuning stage.} During fine-tuning after warm-up, pseudo-labels are generated for spatial-, expression- and fused-views. The routed assignment
provides the main pseudo-labels for evidential learning, while
view-specific assignments are used for local consistency learning. Pseudo-labels are periodically refreshed. After the midpoint of fine-tuning, high-confidence
routed predictions are gradually used to replace pseudo-labels, allowing supervision to transition from clustering-based initialization to the learned evidential model.

The final objective combines representation regularization, evidential
learning, and targeted abstention:
\begin{equation}
\mathcal L_{\mathrm{total}}
=\mathcal L_{\mathrm{Reg}}
+
\lambda_{\mathrm{evid}}\mathcal L_{\mathrm{Evid}}
+
\lambda_{\mathrm{tu}}\mathcal L_{\mathrm{TU}},
\label{eq:total}
\end{equation}
where $\mathcal L_{\mathrm{Reg}}$ regularizes the latent space, $\mathcal L_{\mathrm{Evid}}$ learns reliable
class evidence for routing, and $\mathcal L_{\mathrm{TU}}$ regularizes
regions with unresolved cross-view ambiguity.

\paragraph{Inference.}
The learned fused representation $\mathbf{Z}^{\mathrm{f}}$ is clustered
with the standard mclust method~\cite{bib40} to obtain the spatial
domains $\widehat{\boldsymbol y}^{\,\mathrm{final}}
=
\operatorname{mclust}(\mathbf{Z}^{\mathrm{f}},K)$.

\begin{figure*}[t]
\centering
\includegraphics[width=1.0\textwidth]{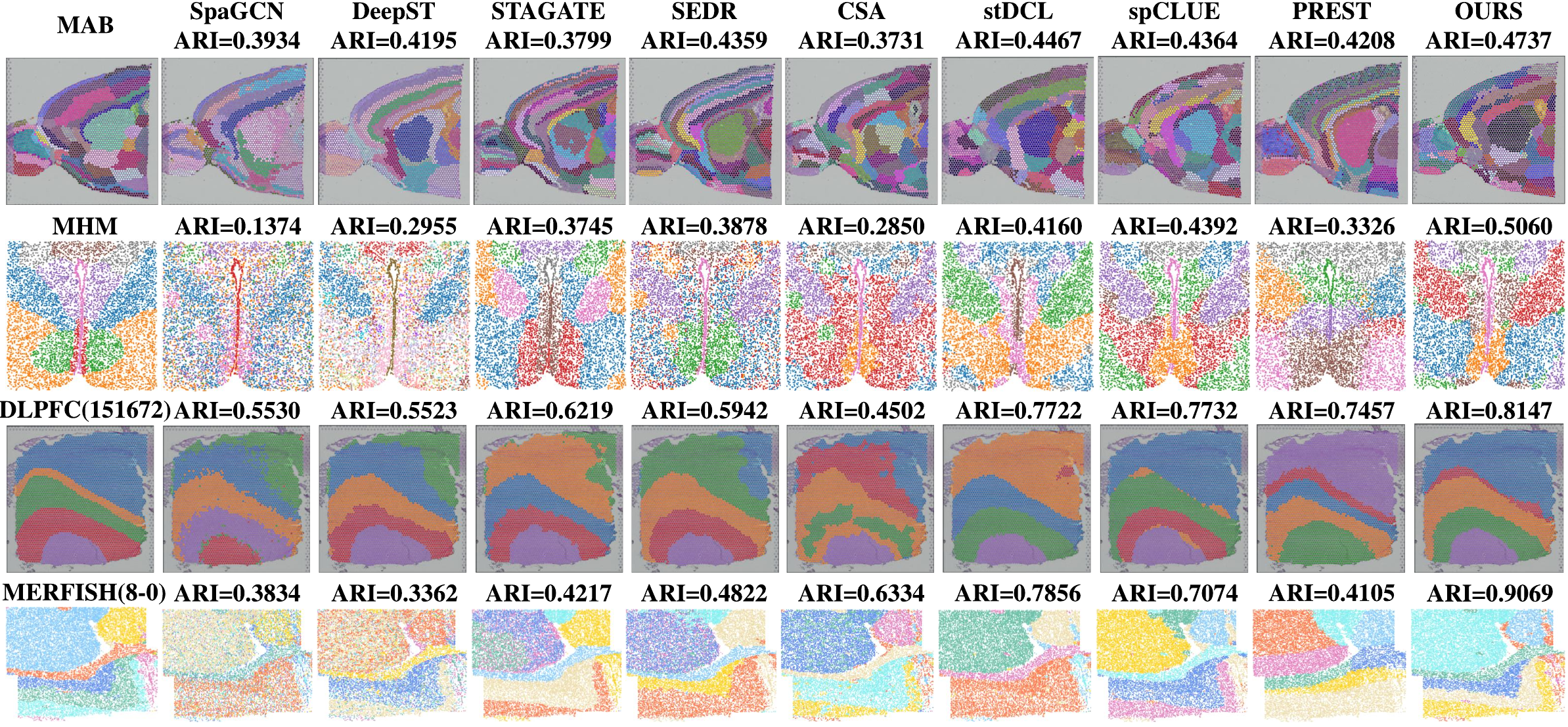} 
\caption{Visualization of spatial domain identification by UFST and competing baseline methods} on the MAB, MHM, DLPFC (151672), and MERFISH (8-0) datasets.
\label{fig2}
\end{figure*}

\section{Experiments}

\subsection{Experimental Setup}
\paragraph{Datasets.} We evaluated UFST on 13 tissue sections from four public benchmarks
spanning different species and sequencing platforms: MERFISH
\cite{bib15}, Mouse Anterior Brain (MAB) \cite{bib16}, Mouse
Hypothalamus MERFISH (MHM) \cite{bib17}, and Human Dorsolateral
Prefrontal Cortex (DLPFC) \cite{bib18}. The MERFISH benchmark contains
nine mouse frontal cortex and striatum sections collected at two
developmental stages. Slices 4-0, 4-1, 4-2, 6-0, 6-1, and 6-2 were
obtained from 4-week-old mice, whereas slices 8-0, 8-1, and 8-2 were
obtained from 90-week-old mice. For DLPFC, we used sections 151671 and
151672, whose manual annotations comprise four cortical layers and
white matter.
\paragraph{Implementation details.}
UFST was implemented in PyTorch and optimized with Adam at a learning
rate of $10^{-3}$ on a single NVIDIA RTX 3090 Ti GPU. We used $200$
warm-up and $500$ fine-tuning epochs, a $200$-dimensional PCA input,
and a latent dimension of $24$. Baselines were evaluated using their
publicly available implementations and recommended configurations.
\paragraph{Baselines and metrics.}
We compare UFST with eight representative ST clustering methods:
SpaGCN, DeepST, STAGATE, SEDR, CSA~\cite{bib11}, stDCL, spCLUE, and PREST.
Performance is evaluated using Adjusted Rand Index
(ARI)~\cite{bib19}, Normalized Mutual Information
(NMI)~\cite{bib20}, and Accuracy (ACC).
\begin{figure}[t]
\centering
\includegraphics[width=\columnwidth]{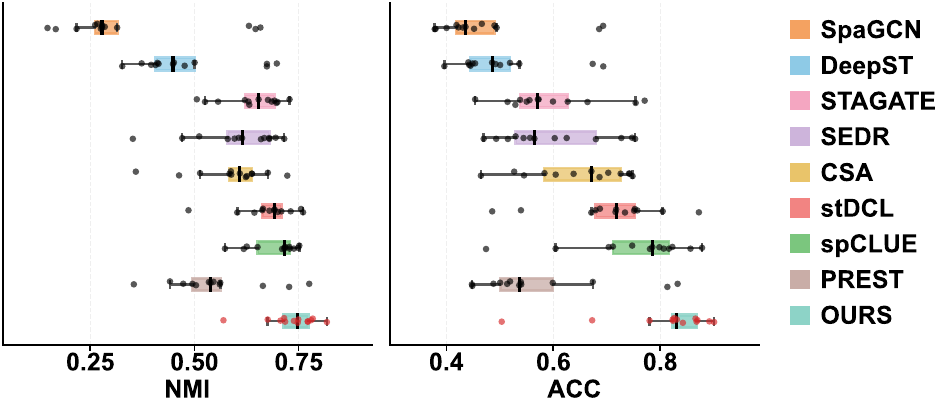}
\caption{Comparison of NMI and ACC between UFST and other advanced methods across different datasets.}
\label{fig3}
\end{figure}

\subsection{Quantitative and Qualitative Results}

Table~\ref{tab:ari_compare} reports the ARI results on 13 ST tissue sections.
UFST achieves the best performance across all datasets (including various tissue types and sequencing platforms), improving
the average ARI over the strongest baseline, spCLUE, by 7.76 percentage
points. Figure~\ref{fig3} further shows consistent gains in NMI and ACC,
with average improvements of 4.01 and 5.48 percentage points,
respectively.  

UFST outperforms both probability-based and uncertainty-aware baselines. Unlike standard fusion mechanisms, UFST uses Dirichlet uncertainty to adapt expression contributions to local spatial reliability and regularizes residual ambiguity through TUG. As shown in Figure~\ref{fig2}, UFST produces more spatially coherent domains with clearer boundaries and fewer fragmented spots than competing methods. This indicates that evidential routing effectively preserves reliable spatial and transcriptional signals while reducing errors in ambiguous regions. 

\subsection{Ablation Study}

To evaluate the contribution of the proposed route-or-abstain
mechanism in UFST, we perform ablation studies on (i)~loss
components and (ii)~evidential routing. 

\paragraph{Loss component ablation.}
As shown in Table~\ref{tab:loss_ablation}, we sequentially remove each
training objective, including 
evidential learning loss ($\mathcal L_{\mathrm{Evid}}$), Targeted Universum loss ($\mathcal L_{\mathrm{TU}}$), reconstruction loss
($\mathcal L_{\mathrm{Rec}}$), and contrastive loss ($L_{\text{CL}}$), while keeping the architecture unchanged.
Removing $\mathcal L_{\mathrm{Evid}}$ leads to degraded performance, demonstrating
the importance of reliability-aware evidence learning for effective
spatial--expression routing. The removal of $\mathcal L_{\mathrm{TU}}$ further
reduces accuracy, indicating that explicit regularization of unresolved
cross-view ambiguity is essential for improving domain boundaries.
The regularization (reconstruction and contrastive) objectives also contribute by
preserving informative transcriptional patterns and structural
consistency.
\begin{table}[t]
\centering
{\small
\setlength{\tabcolsep}{1.7mm}
\renewcommand{\arraystretch}{1.4}
\begin{tabular}{llcccc}
\toprule
Variant & Metric & MERFISH & DLPFC & MHM & MAB \\
\midrule
\multirow{2}{*}{Full UFST} & ARI & \textbf{0.7992} & \textbf{0.8282} & \textbf{0.5060} & \textbf{0.4737} \\
                      & ACC & \textbf{0.8404} & \textbf{0.8788} & \textbf{0.6726} & \textbf{0.5035} \\
\midrule
\multirow{2}{*}{w/o $\mathcal L_{\mathrm{Evid}}$} & ARI & 0.7002 & 0.5216 & 0.4184 & 0.3769 \\
                         & ACC & 0.7490 & 0.6382 & 0.5663 & 0.4586 \\
\midrule                      
\multirow{2}{*}{w/o $\mathcal L_{\mathrm{TU}}$} & ARI & 0.7155 & 0.6714 & 0.4474 & 0.3671 \\
                         & ACC & 0.7917 & 0.7765 & 0.6331 & 0.4553 \\
\midrule
\multirow{2}{*}{w/o $\mathcal L_{\mathrm{Rec}}$} & ARI & 0.6676 & 0.5762 & 0.4518 & 0.3929 \\
                         & ACC & 0.7665 & 0.7103 & 0.6456 & 0.4731 \\                         
\midrule
\multirow{2}{*}{w/o $L_{\text{CL}}$} & ARI & 0.6320 & 0.4892 & 0.1837 & 0.4635 \\
                        & ACC & 0.6998 & 0.6513 & 0.4009 & 0.4909 \\

\bottomrule
\end{tabular}
}
\caption{Loss ablation results on four datasets.}
\label{tab:loss_ablation}
\end{table}
\paragraph{Evidential-routing ablation.}
We evaluate the contribution of evidential routing to feature fusion. \textit{ER$\rightarrow$Gating} and
\textit{ER$\rightarrow$Attention} replace the proposed routing mechanism with deterministic gating and attention-based fusion, respectively.
As shown in Table~\ref{tab:fusion_ablation}, removing evidential routing
consistently decreases performance across datasets. These results show that conditioning the expression contribution on spot-wise spatial uncertainty is more effective than relying solely on a learned fusion operator.

\begin{figure}[t]
\centering
\includegraphics[width=\columnwidth]{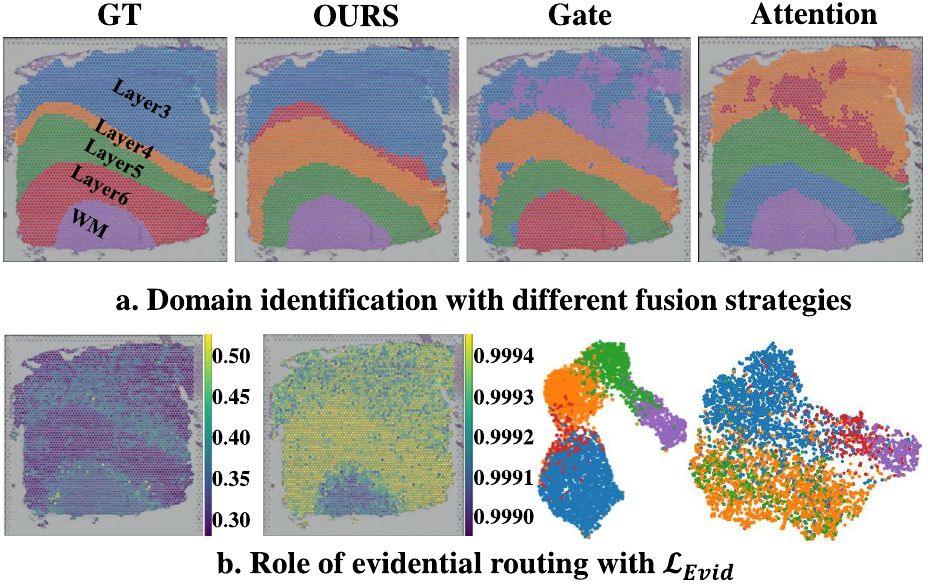}
\caption{Visual comparison of different view fusion strategies and visual ablation of $\mathcal L_{\mathrm{Evid}}$.}
\label{fig4}
\end{figure}

Figure~\ref{fig4} provides qualitative evidence on the DLPFC 151672
dataset. UFST produces domains that better match annotated cortical
layers, while the estimated uncertainty is concentrated mainly around
domain boundaries. This indicates that evidential uncertainty captures
transitional tissue ambiguity and provides an effective basis for both
routing and targeted abstention. Without explicit evidential modeling,
the learned representations become less discriminative and boundary
regions are more frequently misassigned. 

\begin{table}[t]
\centering
{\small
\setlength{\tabcolsep}{1mm}
\renewcommand{\arraystretch}{1.4}
\begin{tabular}{llcccc}
\toprule
Variant & Metric & MERFISH & DLPFC & MHM & MAB \\
\midrule
\multirow{2}{*}{Full UFST} & ARI & \textbf{0.7992} & \textbf{0.8282} & \textbf{0.5060} & \textbf{0.4737} \\
                      & ACC & \textbf{0.8404} & \textbf{0.8788} & \textbf{0.6726} & \textbf{0.5035} \\
\midrule                      
\multirow{2}{*}{\shortstack[l]{ER $\rightarrow$ Gating}} & ARI & 0.6720 & 0.5520 & 0.4066 & 0.3512 \\
                                                        & ACC & 0.7503 & 0.6849 & 0.6011 & 0.4482 \\
\midrule
\multirow{2}{*}{\shortstack[l]{ER $\rightarrow$ Attention}} & ARI & 0.6930 & 0.5991 & 0.4487 & 0.4171 \\
                                                        & ACC & 0.7616 & 0.7341 & 0.6271 & 0.4950 \\

\bottomrule
\end{tabular}
}
\caption{Ablation analysis for fusion methods.}
\label{tab:fusion_ablation}
\end{table}

\begin{figure}[ht]
\includegraphics[width=\columnwidth]{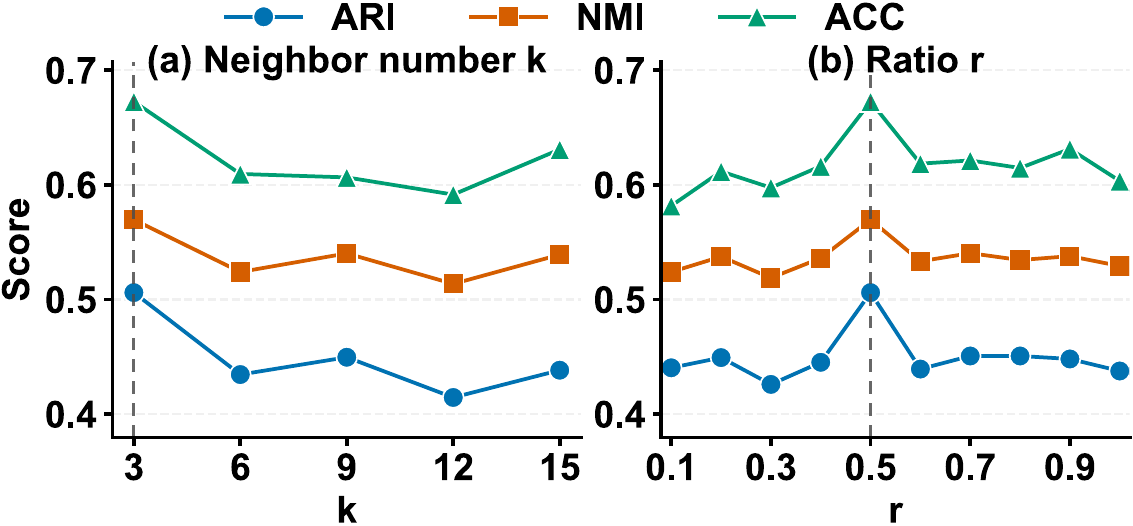}
\caption{Sensitivity analysis of UFST on the MHM dataset with (a) neighbor number and (b) Universum budget ratio.}
\label{fig6}
\end{figure}

\subsection{Parameter Sensitivity Analysis}
We evaluate the sensitivity of UFST to two structural hyperparameters: the neighbor count $k \in \{3,6,9,12,15\}$ (controlling structural locality) and the universum budget ratio $r \in [0.1, 1.0]$ with an interval of $0.1$ (controlling the universum sample count $B=\lceil rN\rceil$). We focus our analysis on the MHM dataset.

As shown in Figure~\ref{fig6}, the model performance on MHM exhibits highly stable and interpretable trends. For the neighbor count, UFST achieves its peak performance at $k=3$, with a slight and stable decline as $k$ increases, indicating that tighter local structures are more beneficial. Regarding the universum budget ratio, we observe a clear unimodal trend centered at $r=0.5$, where all evaluation metrics reach their maximum. Deviating from this optimal ratio in either direction leads to a moderate performance drop, validating that a balanced universum budget is essential for effective model regularization.

\section{Conclusion}

In this work, we proposed \textbf{UFST}, an evidential routing
framework for spatial domain identification in spatial transcriptomics.
Unlike uniform fusion strategies, UFST uses spatial Dirichlet
uncertainty to adapt the contribution of expression information for
each spot. By further identifying joint spatial--expression uncertainty, Targeted Universum Generation provides low-evidence supervision for unresolved boundary regions, forming a unified route-or-abstain mechanism. Extensive experiments on
13 tissue sections from four public benchmarks demonstrate the
effectiveness and robustness of UFST, with consistent improvements
over existing graph-based, self-supervised, and uncertainty-aware
approaches. These results highlight the importance of explicitly
modeling evidence reliability and ambiguity resolution for integrating heterogeneous biological information, and suggest a general strategy for reliable multi-view representation learning beyond spatial transcriptomics.

\section*{Acknowledgments}
This research is supported by the Excellence Fund of Soochow University (No. NH11802725) and the SU-Humanson Joint Project on Intelligent Pharmacology (No. H250106).

\bibliography{UFST}

\end{document}